\RequirePackage{fix-cm}
\NewCommandCopy{\kernelLabel}{\label}
\documentclass[aps,prl,reprint,superscriptaddress,longbibliography,amsmath,amssymb]{revtex4-2}
\newcommand*{\manuscripttitle}{Quantum Equilibrium Propagation without Waiting for a Steady State}
\newcommand{\manuscriptauthorinfo}{
  \author{Shi-Gen Li}
  \affiliation{National Laboratory of Solid State Microstructures and School of Physics, Collaborative Innovation Center of Advanced Microstructures, Nanjing University, Nanjing 210093, China}
  \affiliation{School of Physics and Key Laboratory of Quantum State Construction and Manipulation (Ministry of Education), Renmin University of China, Beijing 100872, China}
  \author{Shengjun Wu}\email{sjwu@nju.edu.cn}
  \affiliation{National Laboratory of Solid State Microstructures and School of Physics, Collaborative Innovation Center of Advanced Microstructures, Nanjing University, Nanjing 210093, China}
  \author{Hua-Lei Yin}\email{hlyin@ruc.edu.cn}
  \affiliation{School of Physics and Key Laboratory of Quantum State Construction and Manipulation (Ministry of Education), Renmin University of China, Beijing 100872, China}
  \affiliation{National Laboratory of Solid State Microstructures and School of Physics, Collaborative Innovation Center of Advanced Microstructures, Nanjing University, Nanjing 210093, China}
  \author{Zeng-Bing Chen}\email{zbchen@nju.edu.cn}
  \affiliation{National Laboratory of Solid State Microstructures and School of Physics, Collaborative Innovation Center of Advanced Microstructures, Nanjing University, Nanjing 210093, China}	
}

\usepackage{graphicx}
\usepackage{pgfplots}
\pgfplotsset{compat=1.18}
\usepackage{braket}
\usepackage{microtype}
\RenewCommandCopy{\label}{\kernelLabel}
\usepackage[hidelinks]{hyperref}

\newtheorem{theorem}{Theorem}
\newtheorem{corollary}{Corollary}[theorem]

\newcommand{\Tr}{\operatorname{Tr}}

\newcommand{\dd}{\mathrm{d}}

\newcommand{\diagop}{\operatorname{diag}}
\newcommand{\proofbegin}{\par\noindent\textit{Proof.}\ }
\newcommand{\proofdone}{\unskip\nobreak\hfill\(\square\)\par}

\usepackage{etoolbox}
\makeatletter
\ExplSyntaxOn
\clist_new:N \g_qep_sm_keys_clist
\cs_new_eq:NN \qep_saved_citation:n 
\cs_set_protected:Npn  #1 {
  \qep_saved_citation:n {#1}
  \str_if_eq:eeT { \@extra@binfo } {SM}
    { \clist_gput_right:Nn \g_qep_sm_keys_clist {#1} }
}
\AtBeginDocument{\clist_gremove_duplicates:N \g_qep_sm_keys_clist}
\cs_new_protected:Npn \SMcitedrefs #1 {
  \clist_if_empty:NF \g_qep_sm_keys_clist
    { #1 \exp_args:NV \cite \g_qep_sm_keys_clist }
}
\cs_new_protected:Npn \SMprintitems {
  \clist_map_inline:Nn \g_qep_sm_keys_clist { \use:c {SMentry@##1} }
}
\cs_new_protected:Npn \PrintSupplementReferences {
  \clist_if_empty:NF \g_qep_sm_keys_clist { \SMreadbbl }
}
\ExplSyntaxOff
\long\def\SMstoreitem[#1]#2#3\BibitemShut#4{%
  \expandafter\def\csname SMentry@#2\endcsname{%
    \SMbibitem[{#1}]{#2}#3\BibitemShut{#4}}}
\newcommand{\SMreadbbl}{%
  \begingroup
  \let\SMbibitem\bibitem
  \let\bibitem\SMstoreitem
  \let\SMendbib\endthebibliography
  \def\endthebibliography{\SMprintitems\SMendbib}%
  \InputIfFileExists{\jobname.bbl}{}{}%
  \endgroup
}
\newcommand{\StartSupplement}{%
  \onecolumngrid\clearpage\clearpage
  \let\@arstrut\@arstrut@org
  \frontmatter@init
  \let\title@column\@firstofone
  \patchcmd{\titleblock@produce}{\label{FirstPage}}{\label{SMFirstPage}}{}{}%
  \patchcmd{\frontmatter@footnotemark}{frontmatter.}{SM.frontmatter.}{}{}%
  \patchcmd{\present@bibnote}{frontmatter.}{SM.frontmatter.}{}{}%
  \patchcmd{\endthebibliography}{LastBibItem}{SMLastBibItem}{}{}%
  \def\@extra@b@citeb{SM}%
  \immediate\write\@auxout{\string\gdef\string\@extra@binfo{SM}}%
}
\newcommand{\EndSupplement}{%
  \immediate\write\@auxout{\string\gdef\string\@extra@binfo{}}%
}
\makeatother

\hypersetup{pdftitle={\manuscripttitle}}

\begin{document}
% Scope the title commands so REVTeX can reuse them for the supplement.
\begingroup
\title{\manuscripttitle}
\manuscriptauthorinfo

\begin{abstract}
Quantum equilibrium propagation probes the full training gradient with one output perturbation. We show that a single interaction between a maximally mixed system and a ground-state ancilla qubit suffices without waiting for a steady state. When the ancilla couples through a fixed Hermitian unitary that anticommutes with the system Hamiltonian, reciprocity is exact at any interaction time and after any finite number of rounds. This condition permits universal approximation even in a single round. Our method could substantially ease the experimental demands of training quantum neural networks.
\end{abstract}

\maketitle
\endgroup

A key challenge in quantum machine learning is to estimate gradients efficiently as the number of trainable parameters grows. In variational quantum circuits, the standard parameter-shift rule typically requires two expectation-value estimates per trainable gate parameter~\cite{mitarai2018quantum,schuld2019evaluating}, though special circuit structures can reduce this cost~\cite{bowles2025backpropagation}. Quantum equilibrium propagation (QEP), a physical learning method, builds on classical equilibrium propagation (EP)~\cite{scellier2017equilibrium,laborieux2021scaling,laydevant2024training} and uses reciprocity to probe all gradient components with a single output perturbation~\cite{massar2025equilibrium,scellier2026quantum,wanjura2025quantum}.

Estimating the response to this perturbation generally requires repeated measurements on fresh copies of the state, even when all relevant observables can be measured jointly~\cite{scellier2026quantum,wanjura2025quantum}. Standard formulations of QEP involve repeatedly preparing energy eigenstates or Gibbs states for the current input, probe field, and trainable parameters~\cite{massar2025equilibrium,wanjura2025quantum}, a process that can be costly~\cite{lin2020near,poulin2009sampling}. In some driven-dissipative systems, selected static susceptibilities are reciprocal even in a nonequilibrium steady state~\cite{gandotra2026equilibrium}.

Here we show that a single interaction per copy suffices for QEP without waiting for a steady state. We couple a maximally mixed system to an ancilla qubit in its ground state through a fixed Hermitian unitary that anticommutes with the system Hamiltonian. Under this condition, the static responses are exactly reciprocal at any interaction time and after any finite number of rounds.

We further prove that this anticommutation condition permits universal approximation for any fixed $R$, even for $R=1$. In simulations of bipartite Ising networks at fixed interaction cost, the lowest median training losses on the tested grid occur at $R=1$ for cosine regression and $R=2$ for XOR prediction. These results suggest that quantum neural networks can be trained effectively with only a few interactions per copy, without waiting for a steady state.

\textit{QEP after any finite number of rounds.---}
Consider a quantum system $S$ with a $d$-dimensional Hilbert space and Hamiltonian $H_S=\sum_j\theta_j A_j$. The controls $\theta_j$ include the fields encoding the inputs, the trainable couplings, and the output fields. We couple $S$ to a single reusable ancilla qubit $a$, as in several protocols for quantum state preparation~\cite{ding2026simple,barreiro2011open}. We initialize $S$ in the maximally mixed state $I_S/d$ and the ancilla in its ground state $\ket{0}_a$. In units with $\hbar=1$, the joint Hamiltonian is
\begin{equation}
 H=H_S\otimes I_a-\frac{\omega}{2}I_S\otimes Z_a+\alpha P\otimes X_a .
 \label{eq:joint}
\end{equation}
The ancilla gap $\omega>0$, coupling strength $\alpha\ne0$, and interaction time $\tau>0$ can be chosen arbitrarily and are held fixed as the controls vary. Here $Z_a\ket0_a=\ket0_a$. The key requirement is that a fixed Hermitian unitary $P$ anticommute with $H_S$ for all control settings,
\begin{equation}
 \{P,H_S\}=0 .
 \label{eq:pairing}
\end{equation}

\begin{figure*}[t]
\centering
\includegraphics[width=\textwidth]{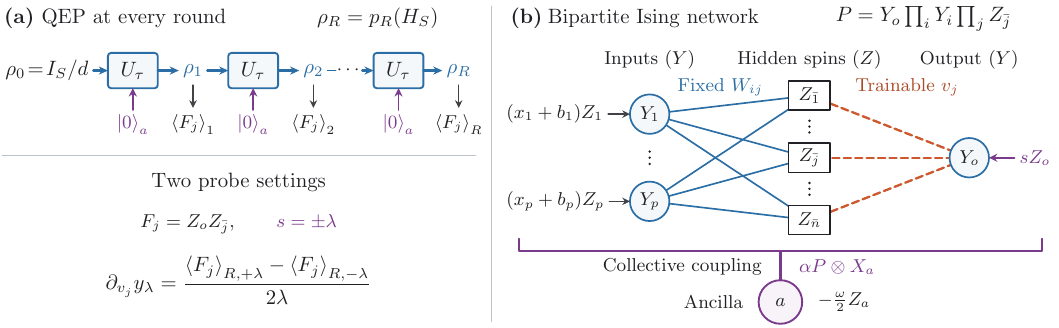}
\caption{\label{fig:protocol}QEP without waiting for a steady state.
(a) Only the ancilla is reset between interactions $U_\tau=e^{-i\tau H}$. Downward arrows mark possible readout rounds. After $R$ rounds, we measure the output and hidden spins in the $Z$ basis on separate copies for $s=\pm\lambda$. The correlations on the dashed bonds in (b) give the gradient of the field-averaged magnetization $y_\lambda$.
(b) Circles and boxes mark the $Y$ and $Z$ factors of $P$, respectively. Solid lines denote input bonds $W_{ij}Z_iZ_{\bar j}$ and dashed lines denote output bonds $v_j Z_oZ_{\bar j}$. We fix $h_k$, $b_i$, and $W_{ij}$ and train only $v_j$. Transverse fields $h_kX_k$ are omitted. The bracket shows the collective coupling to the ancilla.}
\end{figure*}

In each round shown in Fig.~\ref{fig:protocol}(a), we reset only the ancilla to $\ket0_a$. We then apply $U_\tau=e^{-i\tau H}$ to the joint system. After $R$ rounds, the reduced state of $S$ is
\begin{equation}
 \rho_R=\sum_k p_R(E_k)\ket{k}\bra{k}=p_R(H_S).
 \label{eq:rho}
\end{equation}
Here $\ket{k}$ is an eigenstate of $H_S$ with energy $E_k$ and population $p_R(E_k)$ after $R$ rounds. In Sec.~\ref{sec:populations} of the Supplemental Material~\cite{supplemental}, we derive a closed form for $p_R(E)$ by tracking population transfer between eigenstates of opposite energies coupled by $P$.
At fixed $R$, $\alpha$, $\omega$, and $\tau$, the same smooth function $p_R$ applies to all control settings. We can therefore construct a scalar potential $\Psi_R=\Tr G_R(H_S)$ with $G_R'=p_R$. Differentiating the trace~\cite{lewis1996derivatives} gives $\partial_{\theta_j}\Psi_R=\Tr(\rho_R A_j)\equiv\braket{A_j}_R$, even when $[H_S,A_j]\ne0$. The symmetry of mixed derivatives then yields
\begin{equation}
 \frac{\partial\braket{A_j}_R}{\partial\theta_i}
 =\frac{\partial^2\Psi_R}{\partial\theta_i\partial\theta_j}
 =\frac{\partial\braket{A_i}_R}{\partial\theta_j}.
 \label{eq:reciprocity}
\end{equation}
Thus the static responses are exactly reciprocal for any interaction time $\tau>0$ and any finite number of rounds $R\ge1$.

This reciprocity allows us to extract training gradients via QEP~\cite{wanjura2025quantum}. Let $\theta_o$ denote the output field and $A_o$ the corresponding observable. We define the output as $y=\braket{A_o}_R$. For a differentiable loss $\mathcal L(y)$, the chain rule and Eq.~\eqref{eq:reciprocity} give
\begin{equation}
 \frac{\partial\mathcal L}{\partial\theta_j}
 =\frac{\partial\mathcal L}{\partial y}
  \frac{\partial\braket{A_o}_R}{\partial\theta_j}
 =\frac{\partial\mathcal L}{\partial y}
  \frac{\partial\braket{A_j}_R}{\partial\theta_o}.
 \label{eq:qep-gradient}
\end{equation}
Even with one interaction per copy ($R=1$), the linear responses of the $A_j$ to the output field give the full gradient. For multiple outputs $y_o=\braket{A_o}_R$, one joint perturbation along the loss gradient in output space suffices~\cite{wanjura2025quantum}.

The anticommutation condition in Eq.~\eqref{eq:pairing} admits a broad class of many-body Hamiltonians. In fact, for any fixed nontrivial Pauli string $P$, exactly half of all Pauli strings can appear in $H_S$. To see this, write $P=\bigotimes_i P_i$ and Pauli string $Q=\bigotimes_i Q_i$. Since $P^2=I$, Eq.~\eqref{eq:pairing} is equivalent to $PH_SP=-H_S$. Each site at which $P_i$ and $Q_i$ anticommute contributes a minus sign to $PQP$. Thus $Q$ is allowed if and only if the number of such sites is odd. Many Pauli strings $Q$ satisfy this condition, and $H_S$ can be any real linear combination of them, as illustrated by the examples below.

For either choice of $P$ in Table~\ref{tab:allowed}, the two-spin Hamiltonian $H_S$ can be any real linear combination of the eight terms in the corresponding row. For three spins, $P=Y_1Z_2Y_3$ allows 32 distinct terms. The anticommutation condition leaves considerable freedom in the choice of $H_S$, opening up a wide range of possibilities for network design. In Theorem~\ref{th:pauli-uat} of the Supplemental Material~\cite{supplemental}, we use this freedom to establish universal approximation for any fixed finite $R\ge 1$. Our construction allows many-body interactions and uses a readout gain that grows with system size. In Sec.~\ref{sec:swap}, we further show how to preserve universal approximation while heralding entanglement between two control spins after a single round. For the two learning tasks considered below, however, we use a simpler bipartite Ising network to facilitate training and readout.

\begin{table}[htb]
\caption{\label{tab:allowed}Pauli strings that anticommute with $P$.}
\renewcommand{\arraystretch}{1.15}
\begin{ruledtabular}
\begin{tabular}{cc}
$P$ & Allowed terms in $H_S$ \\
\hline
$I_1Z_2$ & $I_1X_2,I_1Y_2,X_1X_2,X_1Y_2,Y_1X_2,Y_1Y_2,Z_1X_2,Z_1Y_2$ \\
$X_1Z_2$ & $I_1X_2,I_1Y_2,X_1X_2,X_1Y_2,Y_1I_2,Y_1Z_2,Z_1I_2,Z_1Z_2$ \\
\end{tabular}
\end{ruledtabular}
\end{table}

\textit{A bipartite Ising network.---}
We now consider Ising networks such as the one shown in Fig.~\ref{fig:protocol}(b). Its $n$ hidden spins $\bar j$ connect $p$ input spins to a single output spin $o$. The system Hamiltonian is
\begin{align}
 H_S(s)={}&\sum_k h_k X_k+\sum_i(x_i+b_i)Z_i+sZ_o\nonumber\\
 &+\sum_j Z_{\bar j}\left(\sum_i W_{ij}Z_i+v_j Z_o\right).
 \label{eq:ising}
\end{align}
Here $k$ runs over all system spins. The longitudinal fields $x_i+b_i$ encode the inputs, and $s$ probes the output spin ($\theta_o=s$, $A_o=Z_o$). We train only the output bonds $v_j$ (dashed lines), keeping the input bonds $W_{ij}$ (solid lines), biases $b_i$, and transverse fields $h_k$ fixed.

For the ancilla coupling in Eq.~\eqref{eq:joint}, we choose
\begin{equation}
 P=Y_o\prod_i Y_i\prod_j Z_{\bar j}.
 \label{eq:string}
\end{equation}
Conjugation by $P$ reverses every $X_k$ and changes the sign of $Z$ only on the input and output spins. Each bond joins one of these spins to a hidden spin, so $PH_S(s)P=-H_S(s)$ as required by Eq.~\eqref{eq:pairing}. The same $Y,Z$ pattern occurs on Ising chains~\cite{dong2022ground} and bipartite lattices~\cite{ye2026algorithmic}.

For $\lambda>0$, we define the network output as the field-averaged magnetization of spin $o$,
\begin{equation}
 y_\lambda(\boldsymbol x,\boldsymbol v)
 =\frac{1}{2\lambda}\int_{-\lambda}^{\lambda}\braket{Z_o}_{R,s}\,\dd s.
 \label{eq:output}
\end{equation}
To estimate $y_\lambda$, we draw $s$ uniformly from $[-\lambda,\lambda]$ for each copy, keep it fixed for all $R$ rounds, and measure $Z_o$ at the end. Field averaging naturally exploits the repeated measurements already required to estimate a quantum expectation value, whereas in classical EP with direct readout, averaging over $s$ generally requires additional runs.

To measure the full gradient of $y_\lambda$, we need only the two probe fields $s=\pm\lambda$. The observable conjugate to $v_j$ is $F_j=\partial_{v_j}H_S=Z_oZ_{\bar j}$. Integrating the reciprocity relation in Eq.~\eqref{eq:reciprocity} over the probe interval gives
\begin{align}
 \partial_{v_j}y_\lambda
 &=\frac{1}{2\lambda}\int_{-\lambda}^{\lambda}\partial_{v_j}\braket{Z_o}_{R,s}\,\dd s\nonumber\\
 &=\frac{1}{2\lambda}\int_{-\lambda}^{\lambda}\partial_s\braket{F_j}_{R,s}\,\dd s\nonumber\\
 &=\frac{\braket{F_j}_{R,+\lambda}-\braket{F_j}_{R,-\lambda}}{2\lambda}.
 \label{eq:endpoints}
\end{align}
Since we choose the field-averaged magnetization $y_\lambda$ as the network output, the centered difference used in EP~\cite{laborieux2021scaling,scellier2023energy} gives the exact gradient $\nabla_{\boldsymbol v}y_\lambda$ for any $\lambda>0$, as shown in Eq.~\eqref{eq:endpoints}. A related identity in classical EP expresses the cost averaged over a nudging interval as a difference quotient of the minimized total energy~\cite{scellier2022agnostic}. For thermal ensembles, a similar identity gives the gradient of the free-energy difference between the nudged and free phases~\cite{litman2025finite}.

In practice, estimating the bond correlations in Eq.~\eqref{eq:endpoints} from a finite number of measurements introduces statistical uncertainty in the gradient estimates. At each endpoint $s=\pm\lambda$, we use $M$ fresh, independent copies of the system. After $R$ rounds, we measure the output and all hidden spins in the $Z$ basis. Let $z_{o,m}^\pm,z_{\bar j,m}^\pm\in\{-1,1\}$ denote the measurement outcomes on copy $m$ at $s=\pm\lambda$. An unbiased estimator of $\partial_{v_j}y_\lambda$ is
\begin{equation}
 \widehat g_j=\frac{1}{2M\lambda}\sum_{m=1}^M
 \left(z_{o,m}^+z_{\bar j,m}^+-z_{o,m}^-z_{\bar j,m}^-\right).
 \label{eq:spin-gradient}
\end{equation}
In Sec.~\ref{sec:spin-readout} of the Supplemental Material~\cite{supplemental}, we show that for fixed $\lambda$, $M=O(\log n)$ copies per endpoint suffice to estimate all $n$ components of $\nabla_{\boldsymbol v}y_\lambda$ simultaneously to a prescribed absolute accuracy and confidence level. If we multiply the output by a readout gain $\Gamma_n>0$, both the gradient estimates and their standard errors scale by $\Gamma_n$. The sufficient sample size for the same absolute accuracy and confidence level therefore scales as $\Gamma_n^2$.

\begin{figure*}[t]
\centering
\includegraphics[width=\textwidth]{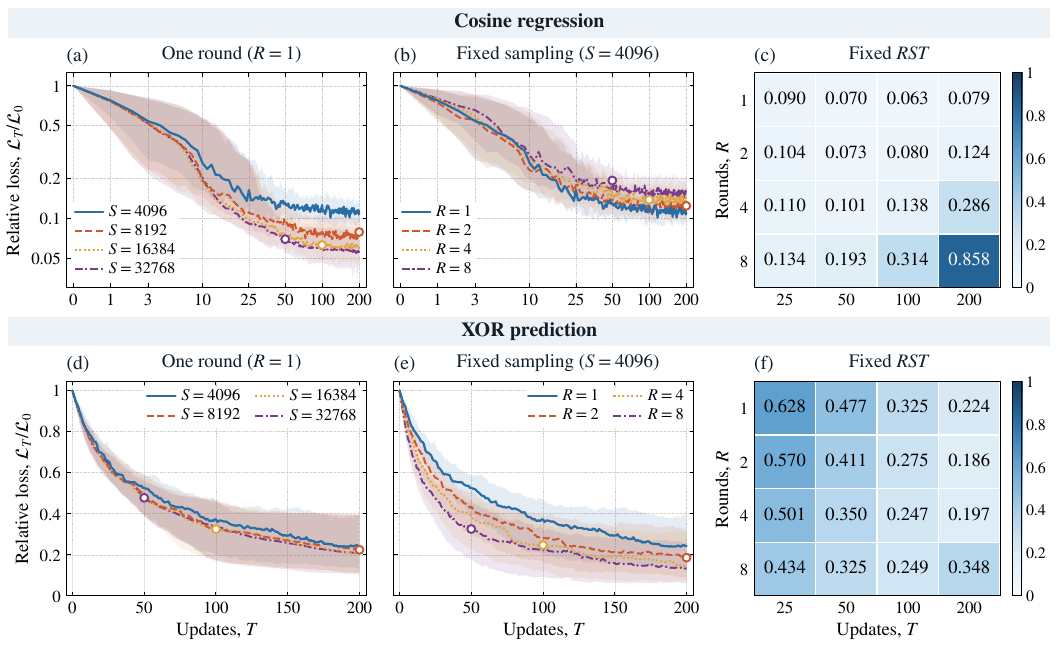}
\caption{\label{fig:regression}Relative training loss for cosine regression (a--c) and XOR prediction (d--f). Each network contributes its median over runs. Curves and heat maps show the median across networks, and shaded bands span the corresponding interquartile range. Panels (a,b) use logarithmic scales for $1+T$ and $\mathcal L_T/\mathcal L_0$, while (d,e) use linear axes. Open circles mark points on the curves at the fixed budget $RST=1\,638\,400$ used in the heat maps (c,f).}
\end{figure*}

\textit{Numerical simulations.---} To assess the performance of our QEP protocol, we numerically study two learning tasks, cosine regression and XOR prediction. Using the bipartite Ising network of Eq.~\eqref{eq:ising}, we compare training performance as we vary the number of interaction rounds per copy $R$, the number of copies per measurement group $S$, and the number of parameter updates $T$. We train only the output bonds $\boldsymbol v$, starting from $\boldsymbol v_0=\boldsymbol 0$ in every run. For each task, we generate 32 networks by drawing the input weights $W_{ij}$ independently and uniformly from $[-1.2,1.2]$. We hold $W$ fixed throughout training. For each setting in Fig.~\ref{fig:regression}, we perform 16 independent training runs on each of the same 32 networks.

For a given input and probe field $s$, applying the channel $R$ times to the maximally mixed state $I_S/d$ gives the state $\rho_R$ in Eq.~\eqref{eq:rho}. For each input and update, we simulate measurements on three independent groups of $S$ copies. We use one group to estimate the field-averaged output $y_\lambda$ defined in Eq.~\eqref{eq:output}. With the other two groups, one at each probe endpoint $s=\pm\lambda$, we estimate its gradient according to Eq.~\eqref{eq:spin-gradient}. We update $\boldsymbol v$ by full-batch gradient descent with learning rate $\eta=8$ and evaluate the relative training loss $\mathcal L_T/\mathcal L_0$ after $T$ updates. Section~\ref{sec:allocation} of the Supplemental Material~\cite{supplemental} gives the training sets and simulation parameters.

We make three observations from Fig.~\ref{fig:regression}. First, the curves in panels (a) and (d) show that increasing $S$ at fixed $R$ and $T$ generally lowers the median relative training loss for both tasks. The improvement is more pronounced for cosine regression. For every network in both tasks, the interquartile range of the final loss across repeated runs is smaller at the largest $S$ tested than at the smallest.

Second, at fixed $S$ and $T$, the effect of $R$ depends on the task. As shown in Fig.~\ref{fig:regression}(b,e), the median loss at the end of training increases with $R$ for cosine regression but decreases with $R$ for XOR. But even for XOR, the smallest $R$ already achieves most of the loss reduction observed at the largest $R$. The fraction of runs in which the sign of $y_\lambda$ correctly predicts all XOR labels is the same in both cases.

Finally, the heat maps in Fig.~\ref{fig:regression}(c,f) compare different allocations of a fixed interaction budget by holding $RST$ constant within each task. For cosine regression, the smallest $R$ gives the lowest median loss at every $T$ tested. For XOR, more rounds help when $T$ is small, but fewer rounds become preferable as $T$ increases. Across the full grid, both tasks achieve their lowest median loss with relatively few rounds per copy.

\textit{Discussion.---}
Our method makes the readout time a design choice for physical learning. At any chosen round, a single output perturbation probes the full training gradient through reciprocity~\cite{massar2025equilibrium,scellier2026quantum,wanjura2025quantum}. In our Ising networks, for example, the same two probe fields and the same measurement basis suffice for any number of trainable bonds.

At each probe field, however, estimating the bond correlations to a given precision requires repeated state preparation. In standard formulations of QEP, the required energy eigenstate or Gibbs state generally depends on the controls~\cite{massar2025equilibrium,wanjura2025quantum}, and preparing it can be costly~\cite{lin2020near,poulin2009sampling}. In our protocol we draw each initial spin configuration uniformly from the computational basis and prepare a single ancilla qubit in its ground state. Under the anticommutation condition in Eq.~\eqref{eq:pairing}, one interaction per copy suffices for exact reciprocity without waiting for a steady state. This could substantially ease the experimental demands of training quantum neural networks with QEP.

Even with state preparation simplified, realizing the collective coupling $\alpha P\otimes X_a$ in Eq.~\eqref{eq:joint} remains the main experimental challenge. We outline two possible approaches to addressing this challenge. For example, in the bipartite Ising network shown in Fig.~\ref{fig:protocol}(b), this term couples the ancilla simultaneously to the $p$ input spins, the $n$ hidden spins, and the output spin. One approach is to decompose the evolution generated by this term into one- and two-qubit gates. Let $C_P$ denote the controlled-$P$ gate with the ancilla as control. For the Pauli string in Eq.~\eqref{eq:string}, $C_P$ consists of a controlled-$Y$ gate on each input and output spin and a controlled-$Z$ gate on each hidden spin. Since $C_P^2=I$ and $C_P(I_S\otimes X_a)C_P=P\otimes X_a$, we have
\begin{equation}
 e^{-i\alpha t P\otimes X_a}
 =C_P\left(I_S\otimes e^{-i\alpha t X_a}\right)C_P .
\end{equation}
This circuit uses $2(p+n+1)$ two-qubit gates and one ancilla rotation for the collective term alone. A Suzuki--Trotter decomposition interleaves these gates with evolutions under the fields and bonds to approximate $U_\tau$~\cite{mukhopadhyay2023synthesizing}. A second approach is to reduce the number of spins coupled to the ancilla by allowing some terms in $H_S$ to act on more spins, as illustrated by the two choices of $P$ in Table~\ref{tab:allowed}.

For future work, we propose to investigate how experimental noise affects reciprocity and the accuracy of gradient estimates. Another important question concerns the choice of network architecture. Although we have established the universal approximation property of the class of networks allowed by Eq.~\eqref{eq:pairing} for any fixed number of rounds, it remains an open question which network architectures can learn a given task efficiently.

\begin{acknowledgments}
\textit{Acknowledgments---}
This study was supported by the National Natural Science Foundation of China (No. 12522419, No. U25D8016, No. 12274223, No. 12475020, No. 92565111), the Fundamental Research Funds for the Central Universities and the Research Funds of Renmin University of China (Grant No. 24XNKJ14).
\end{acknowledgments}

\begin{samepage}
\textit{Data availability---}
The data supporting the findings of this work are available from the authors upon reasonable request.
\par\end{samepage}

\textit{Conflicts of interest---}
The authors declare no conflicts of interest.

\textit{AI use disclosure---}
We used generative AI tools, including DeepSeek V4.1 Flash, to assist with parts of the mathematical derivations, the development of the simulation code, and the revision of the manuscript. We reviewed the derivations and checked selected numerical results. We take full responsibility for this work.

\renewcommand{\bibfont}{\fontsize{8.55}{10}\selectfont\interlinepenalty=10000\relax}
\bibliography{references}

@article{scellier2017equilibrium,
  author  = {Scellier, Benjamin and Bengio, Yoshua},
  title   = {Equilibrium propagation: Bridging the gap between energy-based models and backpropagation},
  journal = {Front. Comput. Neurosci.},
  volume  = {11},
  pages   = {24},
  year    = {2017}
}

@article{laborieux2021scaling,
  author  = {Laborieux, Axel and Ernoult, Maxence and Scellier, Benjamin and Bengio, Yoshua and Grollier, Julie and Querlioz, Damien},
  title   = {Scaling equilibrium propagation to deep {ConvNets} by drastically reducing its gradient estimator bias},
  journal = {Front. Neurosci.},
  volume  = {15},
  pages   = {633674},
  year    = {2021}
}

@article{laydevant2024training,
  author = {Laydevant, J{\'e}r{\'e}mie and Markovi{\'c}, Danijela and Grollier, Julie},
  title = {Training an {Ising} machine with equilibrium propagation},
  journal = {Nat. Commun.},
  volume = {15},
  pages = {3671},
  year = {2024}
}

@article{mitarai2018quantum,
  author = {Mitarai, Kosuke and Negoro, Makoto and Kitagawa, Masahiro and Fujii, Keisuke},
  title = {Quantum circuit learning},
  journal = {Phys. Rev. A},
  volume = {98},
  pages = {032309},
  year = {2018}
}

@article{schuld2019evaluating,
  author  = {Schuld, Maria and Bergholm, Ville and Gogolin, Christian and Izaac, Josh and Killoran, Nathan},
  title   = {Evaluating analytic gradients on quantum hardware},
  journal = {Phys. Rev. A},
  volume  = {99},
  pages   = {032331},
  year    = {2019}
}

@article{bowles2025backpropagation,
  author = {Bowles, Joseph and Wierichs, David and Park, Chae-Yeun},
  title = {Backpropagation scaling in parameterised quantum circuits},
  journal = {Quantum},
  volume = {9},
  pages = {1873},
  year = {2025}
}

@article{massar2025equilibrium,
  author  = {Massar, Serge and Mognetti, Bortolo Matteo},
  title   = {Equilibrium propagation: The quantum and the thermal cases},
  journal = {Quantum Stud. Math. Found.},
  volume  = {12},
  pages   = {6},
  year    = {2025}
}

@article{scellier2026quantum,
  author  = {Scellier, Benjamin},
  title   = {Quantum equilibrium propagation: Gradient-descent training of quantum systems},
  journal = {APL Quantum},
  volume  = {3},
  pages   = {026117},
  year    = {2026}
}

@article{wanjura2025quantum,
  author  = {Wanjura, Clara C. and Marquardt, Florian},
  title   = {Quantum equilibrium propagation for efficient training of quantum systems based on {Onsager} reciprocity},
  journal = {Nat. Commun.},
  volume  = {16},
  pages   = {6595},
  year    = {2025}
}

@article{lin2020near,
  author = {Lin, Lin and Tong, Yu},
  title = {Near-optimal ground state preparation},
  journal = {Quantum},
  volume = {4},
  pages = {372},
  year = {2020}
}

@article{poulin2009sampling,
  author = {Poulin, David and Wocjan, Pawel},
  title = {Sampling from the thermal quantum {Gibbs} state and evaluating partition functions with a quantum computer},
  journal = {Phys. Rev. Lett.},
  volume = {103},
  pages = {220502},
  year = {2009}
}

@misc{gandotra2026equilibrium,
  author        = {Gandotra, Aditya and Noachtar, David D. and Clerk, Aashish A.},
  title         = {Equilibrium propagation in non-equilibrium quantum systems},
  year          = {2026},
  archivePrefix = {arXiv},
  eprint        = {2610.35585},
  primaryClass  = {quant-ph}
}

@article{lewis1996derivatives,
  author = {Lewis, Adrian S.},
  title = {Derivatives of spectral functions},
  journal = {Math. Oper. Res.},
  volume = {21},
  pages = {576--588},
  year = {1996}
}

@article{dong2022ground,
  author = {Dong, Yulong and Lin, Lin and Tong, Yu},
  title = {Ground-state preparation and energy estimation on early fault-tolerant quantum computers via quantum eigenvalue transformation of unitary matrices},
  journal = {PRX Quantum},
  volume = {3},
  pages = {040305},
  year = {2022}
}

@inproceedings{scellier2023energy,
  author = {Scellier, Benjamin and Ernoult, Maxence and Kendall, Jack and Kumar, Suhas},
  title = {Energy-based learning algorithms for analog computing: A comparative study},
  booktitle = {Advances in Neural Information Processing Systems},
  volume = {36},
  pages = {52705--52731},
  year = {2023}
}

@article{ciccarello2022collision,
  author = {Ciccarello, Francesco and Lorenzo, Salvatore and Giovannetti, Vittorio and Palma, G. Massimo},
  title = {Quantum collision models: Open system dynamics from repeated interactions},
  journal = {Phys. Rep.},
  volume = {954},
  pages = {1--70},
  year = {2022}
}

@article{seah2019nonequilibrium,
  author = {Seah, Stella and Nimmrichter, Stefan and Scarani, Valerio},
  title = {Nonequilibrium dynamics with finite-time repeated interactions},
  journal = {Phys. Rev. E},
  volume = {99},
  pages = {042103},
  year = {2019}
}

@article{hoeffding1963probability,
  author = {Hoeffding, Wassily},
  title = {Probability inequalities for sums of bounded random variables},
  journal = {J. Am. Stat. Assoc.},
  volume = {58},
  pages = {13--30},
  year = {1963}
}

@article{mukhopadhyay2023synthesizing,
  author  = {Mukhopadhyay, Priyanka and Wiebe, Nathan and Zhang, Hong Tao},
  title   = {Synthesizing efficient circuits for {Hamiltonian} simulation},
  journal = {npj Quantum Inf.},
  volume  = {9},
  pages   = {31},
  year    = {2023}
}

@article{ding2026simple,
  author = {Ding, Zhiyan and Zhan, Yongtao and Preskill, John and Lin, Lin},
  title = {Simple and efficient end-to-end quantum thermal and ground state preparation},
  journal = {Nat. Phys.},
  volume = {22},
  pages = {1679--1683},
  year = {2026}
}

@misc{mo2026single,
  author = {Mo, Liang-Hong and Lloyd, Jerome and Zhang, Yuxuan and Abanin, Dmitry A. and Lian, Biao},
  title = {Single-shot ground-state preparation via strongly coupled baths},
  year = {2026},
  eprint = {2611.07021},
  archivePrefix = {arXiv},
  primaryClass = {quant-ph}
}

@misc{litman2025finite,
  author = {Litman, Elon},
  title = {Finite-nudge equilibrium propagation in thermal ensembles},
  year = {2025},
  archivePrefix = {arXiv},
  eprint = {2511.22024},
  primaryClass = {cs.LG}
}

@article{ye2026algorithmic,
  author = {Ye, Yangsen and Nan, Jue and Chen, Dong and Zache, Torsten V. and Zhu, Qingling and Zhang, Yiming and Li, Yuan and Chen, Xiawei and Ying, Chong and Zha, Chen and others},
  title = {Algorithmic quantum simulations of quantum thermodynamics},
  journal = {Phys. Rev. Lett.},
  volume = {137},
  pages = {130603},
  year = {2026}
}

@article{prositto2025equilibrium,
  author = {Prositto, Alessandro and Forbes, Madeline and Segal, Dvira},
  title = {Equilibrium and nonequilibrium steady states with the repeated interaction protocol: Relaxation dynamics and energetic cost},
  journal = {Quantum Sci. Technol.},
  volume = {10},
  pages = {025061},
  year = {2025}
}

@article{gonon2025universal,
  author = {Gonon, Lukas and Jacquier, Antoine},
  title = {Universal approximation theorem and error bounds for quantum neural networks and quantum reservoirs},
  journal = {IEEE Trans. Neural Netw. Learn. Syst.},
  volume = {36},
  pages = {11355--11368},
  year = {2025}
}

@article{hornik1991approximation,
  author = {Hornik, Kurt},
  title = {Approximation capabilities of multilayer feedforward networks},
  journal = {Neural Netw.},
  volume = {4},
  pages = {251--257},
  year = {1991}
}

@article{clauser1969proposed,
  author = {Clauser, John F. and Horne, Michael A. and Shimony, Abner and Holt, Richard A.},
  title = {Proposed experiment to test local hidden-variable theories},
  journal = {Phys. Rev. Lett.},
  volume = {23},
  pages = {880--884},
  year = {1969}
}

@misc{scellier2022agnostic,
      title={Agnostic Physics-Driven Deep Learning}, 
      author={Benjamin Scellier and Siddhartha Mishra and Yoshua Bengio and Yann Ollivier},
      year={2022},
      eprint={2205.15021},
      archivePrefix={arXiv},
      primaryClass={cs.LG},
}

@article{barreiro2011open,
  title={An open-system quantum simulator with trapped ions},
  author={Barreiro, Julio T and M{\"u}ller, Markus and Schindler, Philipp and Nigg, Daniel and Monz, Thomas and Chwalla, Michael and Hennrich, Markus and Roos, Christian F and Zoller, Peter and Blatt, Rainer},
  journal={Nature},
  volume={470},
  pages={486--491},
  year={2011},
  publisher={Nature Publishing Group UK, London}
}

@article{kyprianidis2021observation,
  title={Observation of a prethermal discrete time crystal},
  author={Kyprianidis, Antonis and Machado, Francisco and Morong, William and Becker, Patrick and Collins, Kate S and Else, Dominic V and Feng, Lei and Hess, Paul W and Nayak, Chetan and Pagano, Guido and others},
  journal={Science},
  volume={372},
  pages={1192--1196},
  year={2021},
  publisher={American Association for the Advancement of Science}
}

@article{de2026string,
  title={String-breaking dynamics in a quantum simulator},
  author={De, Arinjoy and Lerose, Alessio and Luo, De and Surace, Federica M and Schuckert, Alexander and Bennewitz, Elizabeth R and Ware, Brayden and Morong, William and Collins, Kate S and Davoudi, Zohreh and others},
  journal={Nat. Phys.},
  volume={22},
  pages={1823--1830},
  year={2026},
  publisher={Nature Publishing Group UK, London}
}

@FOOTNOTE{supplemental,
  note = {See the \hyperref[sec:populations]{Supplemental Material} following the references in this paper
          for the derivation of the state after a finite number of rounds,
          proofs of universal approximation, bounds on sampling error,
          and details of the numerical simulations.
          \SMcitedrefs{It includes Refs.~}}
}

\StartSupplement
% !TeX root = main.tex
\setcounter{secnumdepth}{3}
\setcounter{section}{0}
\setcounter{equation}{0}
\setcounter{figure}{0}
\setcounter{table}{0}
\setcounter{theorem}{0}
\setcounter{page}{1}
\renewcommand{\thesection}{S\arabic{section}}
\renewcommand{\thesubsection}{\thesection.\arabic{subsection}}
\renewcommand{\thesubsubsection}{\thesubsection.\arabic{subsubsection}}
\makeatletter
\renewcommand{\p@subsection}{}
\renewcommand{\p@subsubsection}{}
\makeatother
\renewcommand{\theequation}{S\arabic{equation}}
\renewcommand{\thefigure}{S\arabic{figure}}
\renewcommand{\thetable}{S\arabic{table}}
\renewcommand{\thetheorem}{S\arabic{theorem}}
\renewcommand{\thepage}{S\arabic{page}}

\renewcommand{\theHsection}{S.\arabic{section}}
\renewcommand{\theHequation}{S.\arabic{equation}}
\renewcommand{\theHfigure}{S.\arabic{figure}}
\renewcommand{\theHtable}{S.\arabic{table}}
\renewcommand{\theHtheorem}{S.\arabic{theorem}}
\title{Supplemental Material for\texorpdfstring{\\}{ }\manuscripttitle}
\manuscriptauthorinfo
\maketitle
\renewcommand{\citenumfont}[1]{S#1}
\renewcommand{\bibnumfmt}[1]{[S#1]}

\setlength{\abovedisplayskip}{7pt plus 2pt minus 3pt}
\setlength{\belowdisplayskip}{7pt plus 2pt minus 3pt}
\setlength{\abovedisplayshortskip}{2pt plus 2pt}
\setlength{\belowdisplayshortskip}{5pt plus 2pt minus 2pt}

\section{Quantum equilibrium propagation after any finite number of rounds}\label{sec:pulse}\label{sec:populations}
We derive the reduced state $\rho_R$ after any finite number of interaction rounds $R\ge1$, as given in Eq.~\eqref{eq:rho} of the main text. We consider the system Hamiltonian $H_S=\sum_j\theta_j A_j$ and the joint Hamiltonian in Eq.~\eqref{eq:joint}. The sum may include terms with fixed coefficients. We fix a Hermitian unitary $P$, a real coupling strength $\alpha\ne0$, an ancilla gap $\omega>0$, and an interaction time $\tau>0$. We assume that $\{P,H_S\}=0$ on an open set of the variable controls. We suppress identity factors where convenient.

\begin{theorem}[State after $R$ rounds]\label{th:rounds}
Let $\Pi_E$ project onto the eigenspace of $H_S$ at energy $E$. Initialize $S$ once in $I_S/d$. Before each interaction, prepare the ancilla in $\ket0_a$. For every finite $R\ge1$, the reduced state of $S$ after $R$ identical interactions at fixed controls is
\begin{equation}
 \rho_R=\sum_E p_R(E)\Pi_E=p_R(H_S),\qquad
 p_R(E)=\frac{1}{d}\left[1+(q_- - q_+)\sum_{k=0}^{R-1}(1-q_+-q_-)^k\right],
 \label{se:state}
\end{equation}
where
\[
 q_\pm=q_\tau(\pm E),\qquad
 q_\tau(E)=(\alpha\tau)^2\operatorname{sinc}^2(\tau\Omega_E),\qquad
 \Omega_E^2=(E-\omega/2)^2+\alpha^2.
\]
Here $\operatorname{sinc}(0)=1$ and $x\operatorname{sinc}(x)=\sin x$. The same entire function $p_R$ applies to all control settings.
\end{theorem}

\proofbegin Resetting the ancilla to $\ket0_a$ before each interaction gives the same channel in every round~\cite{ciccarello2022collision,seah2019nonequilibrium},
\begin{equation}
 \rho_{r+1}=\Phi_{H_S}(\rho_r),\qquad
 \Phi_{H_S}(\sigma)=\Tr_a\!\left[U_\tau(\sigma\otimes\ket0_a\!\bra0)U_\tau^\dagger\right],
 \qquad U_\tau=e^{-i\tau H}.
 \label{se:channel}
\end{equation}
For each $E>0$, $P$ maps an orthonormal basis $\{\ket{E,\nu}\}_\nu$ at energy $E$ onto one at $-E$ by Eq.~\eqref{eq:pairing}. Each pair $\ket0_E=\ket{E,\nu}$ and $\ket1_E=P\ket{E,\nu}$ forms a qubit of gap $2E$. Since $P^2=I_S$, we have
\begin{equation}
 H_S^{(E)}=E Z_E,\qquad P^{(E)}=X_E,\qquad
 H^{(E)}=E Z_E-\frac{\omega}{2}Z_a+\alpha X_E X_a .
 \label{se:block}
\end{equation}
The $XX$ coupling flips both qubits~\cite{prositto2025equilibrium}. With the system qubit first, we group each initial state with its flipped state and choose the ordered basis $(\ket{00},\ket{11},\ket{10},\ket{01})$. In this basis, Eq.~\eqref{se:block} gives
\begin{equation}
 H^{(E)}=\begin{pmatrix} E-\omega/2&\alpha&0&0\\ \alpha&-E+\omega/2&0&0\\ 0&0&-E-\omega/2&\alpha\\ 0&0&\alpha&E+\omega/2 \end{pmatrix},\qquad
 \bigl(H^{(E)}\bigr)^2=\begin{pmatrix}\Omega_E^2 I_2&0\\ 0&\Omega_{-E}^2 I_2\end{pmatrix},
\end{equation}
where $\Omega_{\pm E}^2=(\pm E-\omega/2)^2+\alpha^2$ as defined in Theorem~\ref{th:rounds}. The two blocks describe the evolution from $\ket{00}$ and $\ket{10}$, with initial system energies $E$ and $-E$, respectively. Let $U_\tau^{(E)}$ denote the restriction of $U_\tau$ in Eq.~\eqref{se:channel} to this four-dimensional subspace. Separating the even and odd powers of $H^{(E)}$ in the Taylor expansion of the exponential gives
\begin{equation}
 U_\tau^{(E)}=e^{-i\tau H^{(E)}}=\sum_{m=0}^{\infty}\frac{(-\tau^2)^m}{(2m)!}\bigl(H^{(E)}\bigr)^{2m}-i\tau\sum_{m=0}^{\infty}\frac{(-\tau^2)^m}{(2m+1)!}\bigl(H^{(E)}\bigr)^{2m+1}.
\end{equation}
Since $\bigl(H^{(E)}\bigr)^2$ is diagonal, the first sum is diagonal. Reading off the $(2,1)$ and $(4,3)$ entries of the second sum gives the two flip amplitudes
\begin{equation}
 \begin{aligned}
 \bra{11}U_\tau^{(E)}\ket{00}&=-i\alpha\tau\sum_{m=0}^{\infty}\frac{(-\tau^2\Omega_E^2)^m}{(2m+1)!}=-i\alpha\tau\operatorname{sinc}(\tau\Omega_E),\\
 \bra{01}U_\tau^{(E)}\ket{10}&=-i\alpha\tau\sum_{m=0}^{\infty}\frac{(-\tau^2\Omega_{-E}^2)^m}{(2m+1)!}=-i\alpha\tau\operatorname{sinc}(\tau\Omega_{-E}).
 \end{aligned}
 \label{se:kraus}
\end{equation}
Taking the squared moduli gives the flip probabilities $q_+=q_\tau(E)$ and $q_-=q_\tau(-E)$, respectively. For either input, the unflipped and flipped components have ancilla states $\ket0_a$ and $\ket1_a$, respectively. Since $\Tr_a(\ket0_a\!\bra1)=\Tr_a(\ket1_a\!\bra0)=0$, tracing out the ancilla removes the cross terms. Using unitarity to determine the probabilities of no flip, we obtain
\begin{equation}
 \begin{aligned}
 \Phi_{H_S}(\ket0_E\!\bra0)&=\Tr_a\!\left[U_\tau^{(E)}\ket{00}\!\bra{00}\bigl(U_\tau^{(E)}\bigr)^\dagger\right]=(1-q_+)\ket0_E\!\bra0+q_+\ket1_E\!\bra1,\\
 \Phi_{H_S}(\ket1_E\!\bra1)&=\Tr_a\!\left[U_\tau^{(E)}\ket{10}\!\bra{10}\bigl(U_\tau^{(E)}\bigr)^\dagger\right]=q_-\ket0_E\!\bra0+(1-q_-)\ket1_E\!\bra1.
 \end{aligned}
\end{equation}
Starting from $\rho_0=I_S/d$, the state remains diagonal in the paired basis after every round. Let $p_r(E)$ denote the population of each eigenstate at energy $E$ after $r$ rounds. The channel preserves the total population of each pair, so $p_r(E)+p_r(-E)=2/d$ for all $r\ge0$. The population at $E$ obeys
\begin{equation}
 p_{r+1}(E)=(1-q_+)p_r(E)+q_-p_r(-E),\qquad p_0(\pm E)=1/d.
 \label{se:transfer}
\end{equation}
For $E>0$, the probability $d\,p_r(E)/2$ of occupying the upper level within a pair obeys the same recurrence as the excitation density of a chiral pair in free-fermion cooling~\cite{mo2026single}.
Substituting $p_r(-E)=2/d-p_r(E)$ into Eq.~\eqref{se:transfer} and iterating for $R$ rounds gives
\begin{equation}
 p_R(E)=\frac{1}{d}\left[1+(q_- - q_+)\sum_{k=0}^{R-1}(1-q_+-q_-)^k\right].
 \label{se:sum}
\end{equation}
Replacing $E$ by $-E$ interchanges $q_+$ and $q_-$, giving $p_R(-E)=2/d-p_R(E)$. In the zero-energy subspace, each eigenstate of $P$ retains its initial population, in agreement with $p_R(0)=1/d$. Since $p_R(E)$ is independent of $\nu$, summing over eigenspaces gives $\rho_R=\sum_E p_R(E)\Pi_E=p_R(H_S)$. The series in Eq.~\eqref{se:kraus} is entire in $\Omega_E^2$, a polynomial in $E$, so $q_\tau$ and hence $p_R$ are entire in $E$.\proofdone

\section{Universal approximation with commuting Pauli strings}\label{sec:approx}
In this section, we show that the anticommutation condition in Eq.~\eqref{eq:pairing} permits universal approximation even when all Pauli terms in $H_S$ commute.

To illustrate the idea, we first consider a two-spin system consisting of a control spin $1$ and an output spin $o$. For a scalar input $x$, we take
\[
 P=X_o,\qquad H_S=Z_o(s+v+xZ_1),
\]
where $v$ is an adjustable bias. Since $X_oZ_oX_o=-Z_o$, we have $PH_SP=-H_S$. In the eigenbasis of $Z_1$, the Hamiltonian takes the block-diagonal form
\[
 H_S=
 \begin{pmatrix}
  (s+v+x)Z_o & 0\\
  0 & (s+v-x)Z_o
 \end{pmatrix}.
\]
Thus the input $x$ enters the two blocks with opposite signs, while the bias $v$ shifts both effective fields by the same amount. We now calculate the output of this two-spin system. Recall from Eq.~\eqref{se:sum} that the population of an eigenstate with energy $E$ after $R$ rounds is $p_R(E)$. Define
\[
 \gamma_R(E)=d\,p_R(E)-1.
\]
Since $p_R(E)+p_R(-E)=2/d$, the function $\gamma_R$ is odd. Moreover, it is independent of the system dimension $d$. For a block with Hamiltonian $EZ_o$, the two eigenstates of $Z_o$ have energies $E$ and $-E$, respectively. Their contribution to the output magnetization is given by their population difference. Since $d=4$ in this example, we have
\[
 \begin{aligned}
 p_R(E)-p_R(-E)
 &=\frac{1+\gamma_R(E)}{4}
 -\frac{1-\gamma_R(E)}{4}\\
 &=\frac{\gamma_R(E)}{2}.
 \end{aligned}
\]
Summing the contributions of the two blocks gives
\[
 \braket{Z_o}_{R,s}
 =\frac{\gamma_R(s+v+x)+\gamma_R(s+v-x)}{2}.
\]
Defining the field-averaged response function
\[
 \sigma(t)=\frac{1}{2\lambda}
 \int_{-\lambda}^{\lambda}\gamma_R(t+s)\,\dd s,
\]
we obtain
\[
 y_\lambda(x;v)
 =\frac{\sigma(v+x)+\sigma(v-x)}{2}.
\]
Since $\gamma_R$ is odd and the averaging interval is symmetric about zero, $\sigma$ is also odd. We can therefore rewrite the output as
\[
 y_\lambda(x;v)
 =\frac{\sigma(x+v)-\sigma(x-v)}{2}.
\]

This expression allows us to control the sign of the output by adjusting only the bias $v$. For any fixed $\delta>0$, define the activation function
\[
 \phi(x)=\frac{\sigma(x+\delta)-\sigma(x-\delta)}{2}.
\]
We then have
\[
 y_\lambda(x;v)=
 \begin{cases}
  \phantom{-}\phi(x), & v=+\delta,\\
  0,                  & v=0,\\
  -\phi(x),           & v=-\delta.
 \end{cases}
\]
The response is even in $x$ for every bias $v$. To approximate functions without this symmetry, we replace $x$ by different affine functions of the input and combine the resulting responses in a direct sum of two-spin blocks.

We use $m$ control spins and one output spin shared by all blocks. The computational basis states of the first $m-1$ control spins label $N=2^{m-1}$ blocks. For $r=1,\ldots,N$, let $\xi(r)$ be the $(m-1)$-bit binary representation of $r-1$. In block $r$, we choose a coupling $t_r(\boldsymbol x)=\boldsymbol w_r\cdot\boldsymbol x+b_r$ between the $m$th control spin and the output spin, and a bias $v_r$ on the output spin. The Hamiltonian is
\begin{equation}
 H_S(\boldsymbol x;s)=\sum_{r=1}^{N}\ket{\xi(r)}\!\bra{\xi(r)}\otimes H_r
 =\bigoplus_{r=1}^{N}H_r,\qquad
 H_r=Z_o\big[s+v_r+t_r(\boldsymbol x)Z_m\big].
 \label{se:pauli-blocks}
\end{equation}
Within each block, the two eigenvalues of $Z_m$ determine the sign of $t_r(\boldsymbol x)$. Writing $\xi_i(r)$ for the $i$th bit of $\xi(r)$, we express each block projector as
\begin{equation}
 \ket{\xi(r)}\!\bra{\xi(r)}=\bigotimes_{i=1}^{m-1}\frac{I_i+(-1)^{\xi_i(r)}Z_i}{2}.
 \label{se:binary-projector}
\end{equation}
For $m=2$, the first control spin has two computational basis states, and Eq.~\eqref{se:pauli-blocks} reduces to
\[
 \begin{aligned}
 H_S={}&\ket0\!\bra0\otimes Z_o(s+v_1+t_1Z_2)\\
 &+\ket1\!\bra1\otimes Z_o(s+v_2+t_2Z_2),
 \end{aligned}
\]
where we have suppressed the argument of $t_r$. Writing $Z=\diagop(1,-1)$, we obtain
\[
 H_S=
 \begin{pmatrix}
  \boxed{\begin{matrix}
   (s+v_1+t_1)Z & 0\\
   0 & (s+v_1-t_1)Z
  \end{matrix}} & 0\\[6pt]
  0 & \boxed{\begin{matrix}
   (s+v_2+t_2)Z & 0\\
   0 & (s+v_2-t_2)Z
  \end{matrix}}
 \end{pmatrix}.
\]
Each box is a copy of the two-spin example. Even when $t_1=t_2$, we can adjust $v_1$ and $v_2$ independently. Repeating an affine function in several blocks will let us control the magnitude of its coefficient as well as its sign. A related construction uses block-diagonal unitaries in quantum circuits~\cite{gonon2025universal}.

\begin{theorem}[Universal approximation with a prescribed Pauli string]\label{th:pauli-uat}
Fix the input dimension $p\ge1$, the pulse settings of Theorem~\ref{th:rounds}, a finite $R\ge1$, $\lambda>0$, and $\delta>0$. For each $m\ge1$, let $P_m$ be any nontrivial Pauli string on $m+1$ spins. Choose positive gains with $\Gamma_m\to\infty$ and $\Gamma_m/2^{m-1}\to0$, for example $\Gamma_m=m$.

For each $m$, we can fix the output spin and the local Pauli axes independently of the target so that all Pauli strings in $H_S$ commute with one another and anticommute with $P_m$. For every compact $K\subset\mathbb R^p$, every $g\in C(K,\mathbb R)$, and every $\varepsilon>0$, all sufficiently large $m$ admit a choice of affine functions $t_r$ and biases $\boldsymbol v\in\{-\delta,0,\delta\}^N$ such that
\[
 \|\Gamma_m y_\lambda-g\|_{\infty,K}<\varepsilon .
\]
\end{theorem}

\proofbegin Choose a site $o$ where $P_m$ acts nontrivially and call its local factor $X_o$. On each control spin, choose the local axes so that the corresponding factor of $P_m$ is either $I$ or $Z$. By Eqs.~\eqref{se:pauli-blocks} and~\eqref{se:binary-projector}, every Pauli string appearing in $H_S$ contains $Z_o$ and only $I$ or $Z$ on the control spins. These strings therefore commute with one another and anticommute with $P_m$ at the output spin alone.

The state inherits the same block structure. Since $d=4N$ and $\gamma_R$ is independent of $d$, Theorem~\ref{th:rounds} gives
\[
 \rho_R=\frac1N\bigoplus_{r=1}^N \rho_{R,r},\qquad
 \rho_{R,r}=\frac{I_4+\gamma_R(H_r)}{4}.
\]
The energies in $H_r$ occur in opposite pairs. Since $\gamma_R$ is odd, $\Tr\gamma_R(H_r)=0$ and $\Tr\rho_{R,r}=1$. Each block therefore gives the two-spin response with weight $1/N$. For $v_r=c_r\delta$ with $c_r\in\{-1,0,1\}$, the field average is
\begin{equation}
 y_\lambda(\boldsymbol x)
 =\frac1N\sum_{r=1}^N y_\lambda(t_r(\boldsymbol x);v_r)
 =\frac1N\sum_{r=1}^N c_r\phi(t_r(\boldsymbol x)).
 \label{se:pauli-average}
\end{equation}

\paragraph{Universal approximation with unrestricted coefficients.}
By Hornik's theorem~\cite{hornik1991approximation}, finite sums $\sum_j a_j\phi(\boldsymbol w_j\cdot\boldsymbol x+b_j)$ with real parameters are dense in $C(K,\mathbb R)$ whenever $\phi$ is continuous, bounded, and nonconstant.

To check these conditions, recall that $q_\tau(E)$ is symmetric about $\omega/2$, decays at infinity, and is nonzero somewhere since $\tau\Omega_E$ ranges over $[\tau|\alpha|,\infty)$. If it were also symmetric about zero, it would have period $\omega$, contradicting this decay. Thus $q_+\ne q_-$ at some energy. There $|1-q_+-q_-|<1$, so the geometric sum in Eq.~\eqref{se:sum} is positive and $\gamma_R(E)\ne0$.

For finite $R$, $\gamma_R$, $\sigma$, and $\phi$ are continuous and vanish at infinity. If $\sigma\equiv0$, differentiating its defining integral would give $\gamma_R(t+\lambda)=\gamma_R(t-\lambda)$ for all $t$, again contradicting decay. Likewise, $\phi\equiv0$ would make $\sigma$ periodic with period $2\delta$. Thus $\phi$ is bounded and nonconstant. By Hornik's theorem, there exist finitely many affine functions $f_k$ and real coefficients $a_k$ such that
\begin{equation}
 \left\|g-\sum_{k=1}^J a_k\phi(f_k)\right\|_{\infty,K}<\frac{\varepsilon}{2}.
 \label{se:pauli-activation}
\end{equation}

\paragraph{Approximating real coefficients with discrete biases.}
By Eq.~\eqref{se:pauli-average}, each block with $t_r=f_k$ contributes $0$ or $\pm\Gamma_m/N$ to the coefficient of $\phi(f_k)$ in the amplified output. To approximate $a_k$, we choose $n_k$ to be the nearest integer to $N|a_k|/\Gamma_m$. Since $J$ and the $a_k$ are fixed as $m$ grows, the fraction of blocks required satisfies
\[
 \frac{1}{N}\sum_{k=1}^J n_k
 \le \frac{1}{\Gamma_m}\sum_{k=1}^J |a_k|+\frac{J}{2N}
 \longrightarrow 0.
\]
Thus, for all sufficiently large $m$, we can assign $n_k$ distinct blocks to each $f_k$. In these blocks, set $t_r=f_k$ and $v_r=\delta\operatorname{sgn}(a_k)$. Set $v_r=0$ in all unused blocks.

The resulting coefficient of $\phi(f_k)$ is $\operatorname{sgn}(a_k)n_k\Gamma_m/N$, which differs from $a_k$ by at most $\Gamma_m/(2N)$. Hence
\begin{equation}
 \left\|\Gamma_m y_\lambda-\sum_{k=1}^J a_k\phi(f_k)\right\|_{\infty,K}
 \le \frac{J\Gamma_m}{2N}\|\phi\|_\infty\longrightarrow0.
 \label{se:pauli-rounding}
\end{equation}
For sufficiently large $m$, this error is less than $\varepsilon/2$. Combining Eqs.~\eqref{se:pauli-activation} and~\eqref{se:pauli-rounding} by the triangle inequality proves the claim.\proofdone

Theorem~\ref{th:pauli-uat} concerns the Hamiltonians allowed by Eq.~\eqref{eq:pairing}. The construction can use up to $2^m$ commuting Pauli strings, including interactions among all $m+1$ spins. Restricting the interactions to the bipartite Ising form in Eq.~\eqref{eq:ising} requires a separate expressivity argument. A single output spin can give several outputs if we also read the block label. For $m=2$, measure $Z_1$ and $Z_o$ together. Record $(z_o,0)$ if $Z_1$ gives $+1$ and $(0,z_o)$ if it gives $-1$, where $z_o$ is the outcome of measuring $Z_o$. For $q\ge2$ outputs and $N\ge q$, partition the $N$ block labels into $q$ sets $\mathcal I_1,\ldots,\mathcal I_q$ whose sizes differ by at most one. Fix the partition independently of the target. For each component $j$, define
\[
 A_o^{(j)}=\left(\sum_{r\in\mathcal I_j}\ket{\xi(r)}\!\bra{\xi(r)}\right)\otimes I_m\otimes Z_o,\qquad
 y_{\lambda,j}(\boldsymbol x)=\frac{1}{2\lambda}\int_{-\lambda}^{\lambda}\braket{A_o^{(j)}}_{R,s}\,\dd s .
\]
Here $I_m$ acts on the $m$th control spin. In the local axes used above, these observables commute with one another, anticommute with $P_m$, and sum to $Z_o$. Measuring the first $m-1$ control spins identifies the block $r$. We record $z_o$ in the component $j$ for which $r\in\mathcal I_j$ and zero in all other components. We draw $s$ uniformly from $[-\lambda,\lambda]$ for each copy and average each component over all copies, including those that contribute zero.

\begin{corollary}[Universal approximation of vector-valued functions]\label{cor:vector-uat}
Under the assumptions of Theorem~\ref{th:pauli-uat}, fix $q\ge2$ and use the readout above. For every compact $K\subset\mathbb R^p$, every $\boldsymbol g=(g_1,\ldots,g_q)\in C(K,\mathbb R^q)$, and every $\varepsilon>0$, all sufficiently large $m$ admit a single choice of affine functions $t_r$ and biases $\boldsymbol v\in\{-\delta,0,\delta\}^N$ such that
\[
 \sup_{\boldsymbol x\in K}\max_{1\le j\le q}
 \left|\Gamma_m y_{\lambda,j}(\boldsymbol x)-g_j(\boldsymbol x)\right|<\varepsilon .
\]
\end{corollary}

\proofbegin Each block still has weight $1/N$. With $v_r=c_r\delta$, the calculation in Eq.~\eqref{se:pauli-average} gives
\[
 y_{\lambda,j}(\boldsymbol x)=\frac1N\sum_{r\in\mathcal I_j}c_r\phi(t_r(\boldsymbol x)).
\]
Apply the scalar construction to each $g_j$ with accuracy $\varepsilon$, using the same $N$ and $\Gamma_m$ for all components. Let $n_j(m)$ be the number of blocks with nonzero bias used for $g_j$. The counting estimate in the scalar proof gives $n_j(m)/N\to0$, while $|\mathcal I_j|/N\to1/q$. Since $q$ is fixed, $n_j(m)\le|\mathcal I_j|$ holds for every $j$ once $m$ is sufficiently large.

Place the blocks for $g_j$ in $\mathcal I_j$ and set all unused biases to zero. Each active block still contributes a coefficient of $\pm\Gamma_m/N$ to its component and zero to the others. Hence all $q$ scalar approximations hold simultaneously.\proofdone

\subsection{Universal approximation with entangled control spins}\label{sec:swap}
The Hamiltonian in Eq.~\eqref{se:pauli-blocks} is diagonal in a product basis, so the system state after each round is fully separable. We now show how to retain universal approximation with commuting Pauli terms while two additional spins exhibit a conditional Bell violation after one round.

\paragraph{A three-spin example.}
First consider an output spin $o$ coupled to two control spins $A$ and $B$ through the SWAP operator $W_{AB}$. With $I_{AB}=I_AI_B$, take
\begin{equation}
 W_{AB}=\frac{I_AI_B+X_AX_B+Y_AY_B+Z_AZ_B}{2},\qquad
 H_S(s)=Z_o\otimes\left(sI_{AB}+\tfrac12 W_{AB}\right),\qquad
 P=X_o\otimes I_{AB}.
 \label{se:swap-model}
\end{equation}
The four Pauli strings in $H_S$ commute with one another and anticommute with $P$. Take $R=1$ and $(\omega,\alpha,\tau,\lambda)=(1,1/2,3,1/4)$. Since $W_{AB}^2=I_{AB}$, the two eigenspaces of $W_{AB}$ give effective fields $s\pm1/2$ on the output spin. Averaging Eq.~\eqref{se:state} over the probe field gives opposite responses $\sigma(\pm1/2)$ in these two eigenspaces. The resulting system state is
\begin{equation}
 \bar\rho=\frac{1}{2\lambda}\int_{-\lambda}^{\lambda}\rho_1(s)\,\dd s
 =\frac{I_o\otimes I_{AB}-c Z_o\otimes W_{AB}}{8},
 \qquad c=-\sigma(1/2)\simeq0.895236 .
 \label{se:swap-state}
\end{equation}

\paragraph{Entanglement and a conditional Bell test.}
Tracing out the output spin in Eq.~\eqref{se:swap-state} gives $\Tr_o\bar\rho=I_{AB}/4$. To reveal the quantum correlations between spins $A$ and $B$, we first measure $Z_o$ and announce the outcome before the two observers independently choose their local measurement settings. The outcome $+1$ occurs with probability $p_+=(2-c)/4$ and prepares the conditional state
\[
 \rho_{AB\mid +}
 =\frac{{}_o\bra0\bar\rho\ket0_o}{p_+}
 =\frac{I_{AB}-cW_{AB}}{4-2c}.
\]
We choose the following local measurement observables for spins $A$ and $B$,
\[
 M_0=Z_A,\qquad M_1=X_A,\qquad
 N_0=-\frac{Z_B+X_B}{\sqrt2},\qquad
 N_1=-\frac{Z_B-X_B}{\sqrt2}.
\]
Let $E_{ij}$ denote the correlation between the measurement outcomes of $M_i$ and $N_j$ conditioned on $Z_o=+1$. Any local hidden-variable model satisfies the Clauser--Horne--Shimony--Holt (CHSH) inequality~\cite{clauser1969proposed}
\[
 |S_+|=\left|E_{00}+E_{01}+E_{10}-E_{11}\right|\le 2.
\]
For the conditional state $\rho_{AB\mid +}$, direct calculation gives
\[
 E_{ij}=\Tr[\rho_{AB\mid +}(M_i\otimes N_j)],
 \qquad
 E_{00}=E_{01}=E_{10}=-E_{11}=\frac{c}{\sqrt2(2-c)}.
\]
We therefore obtain
\begin{equation}
 S_+=\frac{2\sqrt2\,c}{2-c}\simeq 2.292>2.
 \label{se:swap-chsh}
\end{equation}

\paragraph{Preserving universal approximation.}
In each block of Eq.~\eqref{se:pauli-blocks}, couple both $v_r$ and $t_r(\boldsymbol x)Z_m$ to the same two added spins $A,B$, leaving the probe field unchanged. With identity factors suppressed, take
\begin{equation}
 H'_S(\boldsymbol x;s)=\bigoplus_{r=1}^N
 Z_o\big[s+(v_r+t_r(\boldsymbol x)Z_m)W_{AB}\big].
 \label{se:swap-extension}
\end{equation}
For any nontrivial $P_{m+2}$, choose $o$ and the local axes as in Theorem~\ref{th:pauli-uat}. The $m+2\ge3$ remaining factors are each $I$ or $Z$. Choose two identical factors for $A,B$ and use the other sites for the original controls. Both $I_AI_B$ and $Z_AZ_B$ commute with every Pauli term of $W_{AB}$. Hence the system terms still commute with one another and anticommute with $P_{m+2}$.

For each $r$, the eigenvalues $+1$ and $-1$ of $W_{AB}$ have multiplicities three and one. Each SWAP eigenvector in an orthonormal eigenbasis gives a two-spin block of weight $1/(4N)$ by Eq.~\eqref{se:sum}. The three symmetric states preserve the response, while the antisymmetric state reverses both $t_r$ and $v_r$. Since $\sigma$ is odd, $y_\lambda(-t_r;-v_r)=-y_\lambda(t_r;v_r)$. Hence for any finite $R\ge1$ and $\lambda>0$,
\begin{equation}
 y'_\lambda(\boldsymbol x)
 =\frac1{4N}\sum_{r=1}^N\big[3y_\lambda(t_r;v_r)+y_\lambda(-t_r;-v_r)\big]
 =\tfrac12 y_\lambda(\boldsymbol x).
 \label{se:swap-gain}
\end{equation}
Doubling the gain recovers the original prediction. For prescribed gains $\Gamma_{m+2}$, apply Theorem~\ref{th:pauli-uat} with $\widetilde\Gamma_m=\Gamma_{m+2}/2$. Then $\widetilde\Gamma_m\to\infty$ and $\widetilde\Gamma_m/N\to0$.

\paragraph{Retaining the Bell violation.}
At the one-round settings above, take $m\ge2$ and set $t_r(\boldsymbol x)=1/2$ and $v_r=0$ in the $N/2$ blocks with $Z_1=+1$. These blocks contribute zero to the mean output. Since the fraction of blocks required in the proof of Theorem~\ref{th:pauli-uat} tends to zero, the remaining $N/2$ blocks suffice for all sufficiently large $m$.

In the sector $Z_1=Z_m=+1$, every selected block has the same system Hamiltonian on $o,A,B$ as in Eq.~\eqref{se:swap-model}. Each block has weight $1/N$, and both signs of $Z_m$ are equally likely within each block by Eq.~\eqref{se:sum}. The sector therefore has probability $1/4$. Write $H_{oAB}(s)$ for the three-spin system Hamiltonian in Eq.~\eqref{se:swap-model}. By Theorem~\ref{th:rounds}, the normalized state of $o,A,B$ in this sector is $[I_{oAB}+\gamma_1(H_{oAB}(s))]/8$ for either choice of the factors on $A,B$ in $P_{m+2}$, namely $I_AI_B$ or $Z_AZ_B$. Averaging over $s$ gives Eq.~\eqref{se:swap-state}.

We herald a trial when $Z_1=Z_m=Z_o=+1$, before the observers choose their settings. The heralding probability $\frac14\cdot\frac{2-c}{4}=\frac{2-c}{16}$ is independent of the input, target, and $m$. The heralded trials give the CHSH value in Eq.~\eqref{se:swap-chsh}. The prediction in Eq.~\eqref{se:swap-gain} uses all trials.

\section{Sampling error after a finite number of rounds}\label{sec:spin-readout}
In this section, we quantify the sampling error in the gradient readout after any finite number of rounds. In particular, we derive a sufficient sample size for estimating all $n$ components of $\boldsymbol g=\nabla_{\boldsymbol v}y_\lambda$ simultaneously to a prescribed accuracy and confidence level.

Fix the input, the trainable couplings and the number of rounds $R\ge1$. Consider any observables $F_j$ satisfying Eq.~\eqref{eq:endpoints} and let $L=\max_j\|F_j\|_{\rm op}$. If $L=0$, the sampling error vanishes. For each $j$, measure $F_j$ projectively on $2M$ independent copies, $M$ at each endpoint. Replacing the two expectations by their sample means gives an unbiased estimator $\widehat g_j$, a sum of $2M$ independent terms in $[-L/(2M\lambda),L/(2M\lambda)]$. For $L>0$, a union bound and Hoeffding's inequality~\cite{hoeffding1963probability} give
\begin{equation}
 \Pr\!\left(\|\widehat{\boldsymbol g}-\boldsymbol g\|_\infty>\epsilon\right)
 \le \sum_{j=1}^n \Pr\!\left(|\widehat g_j-g_j|>\epsilon\right)
 \le 2n\exp(-M\lambda^2\epsilon^2/L^2),\qquad \epsilon>0 .
 \label{se:sampling}
\end{equation}
This bound allows correlations between components. Noncommuting observables can be measured on separate copies.

In Eq.~\eqref{eq:spin-gradient}, the $F_j=Z_oZ_{\bar j}$ commute, so the same $2M$ copies give all $n$ estimates. Here $L=1$. For $0<\delta<1$, $M\ge\log(2n/\delta)/(\lambda^2\epsilon^2)$ copies per endpoint ensure $\|\widehat{\boldsymbol g}-\boldsymbol g\|_\infty\le\epsilon$ with probability at least $1-\delta$.

For the amplified output $\Gamma_n y_\lambda$ with $\Gamma_n>0$, the gradient estimator is $\Gamma_n\widehat{\boldsymbol g}$. Replacing $\epsilon$ by $\epsilon/\Gamma_n$ in Eq.~\eqref{se:sampling} shows that $M\ge\Gamma_n^2\log(2n/\delta)/(\lambda^2\epsilon^2)$ copies per endpoint suffice for the same absolute accuracy and confidence level.

\section{Numerical simulations}\label{sec:allocation}

For both tasks in Fig.~\ref{fig:regression}, we use the bipartite Ising network of Eq.~\eqref{eq:ising} with a single output spin. We set $h_k=0.6$ on every system spin, $b_1=1.3$, $\Gamma_n=1$, and $(\omega,\alpha,\tau,\lambda)=(1,0.5,3,0.25)$. For cosine regression, we use one input spin and four hidden spins. We train on $N=9$ inputs $x_\mu=-1+\mu/4$ with targets $t_\mu=0.02\cos(\pi x_\mu)$ for $\mu=0,\ldots,8$. For XOR, we use two input spins and five hidden spins, with $b_2=0$. We train on all $N=4$ input pairs $(x_1,x_2)\in\{-1,1\}^2$ with targets $t=-0.02x_1x_2$.

To relate our simulations to experiment, let $\Delta_a$ denote the effective level splitting of the uncoupled ancilla. The interaction time $t_{\rm int}$ per round satisfies $\Delta_a t_{\rm int}/\hbar=\omega\tau=3$, so each interaction lasts just under half the free precession period of the ancilla. For example, $\Delta_a/(2\pi\hbar)=400\,\mathrm{Hz}$ gives $t_{\rm int}\simeq1.19\,\mathrm{ms}$. Here $\Delta_a/2$ matches the magnitude of the $z$-field coefficient in the trapped-ion Ising experiment of Kyprianidis \emph{et al.}~\cite{kyprianidis2021observation}. The single-round interaction time lies within the range probed by De \emph{et al.}~\cite{de2026string}, who tracked the dynamics of a 13-spin trapped-ion chain for over $4\,\mathrm{ms}$.

At step $k$, let $y_{\mu,k}=y_\lambda(\boldsymbol x_\mu,\boldsymbol v_k)$. Since the probe field is drawn independently for each copy, the number of $Z_o=+1$ outcomes in $S$ measurements follows a binomial distribution with success probability $(1+y_{\mu,k})/2$. We draw this count $K_{\mu,k}$ directly and set $\widehat y_{\mu,k}=2K_{\mu,k}/S-1$. We sample all bond outcomes jointly on two further independent groups of $S$ copies, one at each endpoint. These samples give $\widehat{\boldsymbol g}_{\mu,k}$ via Eq.~\eqref{eq:spin-gradient} with $M=S$. We evaluate the loss using the expectation values and update the parameters using the sampled estimates,
\begin{equation}
 \mathcal L_k=\frac12\sum_\mu (y_{\mu,k}-t_\mu)^2,\qquad
 \boldsymbol v_{k+1}=\boldsymbol v_k-\eta\sum_\mu
 (\widehat y_{\mu,k}-t_\mu)\widehat{\boldsymbol g}_{\mu,k}.
 \label{se:sim-step}
\end{equation}
For each task in Fig.~\ref{fig:regression}, we use the same 32 networks across all training configurations, with 16 independent runs per network. The common learning rate $\eta=8$ was selected using a separate set of cosine regression networks. Training on $N$ inputs requires $3NRST$ applications of $U_\tau$. For each curve in Fig.~\ref{fig:regression}(a,b,d,e), we keep $R$ and $S$ fixed and record the relative training loss after each update. For the heat maps in Fig.~\ref{fig:regression}(c,f), we fix the interaction budget within each task by setting $S=1\,638\,400/(RT)$.

For each network in Fig.~\ref{fig:regression}(a,d), we computed the interquartile range of $\mathcal L_{200}/\mathcal L_0$ across its 16 runs. At $R=1$, this range was smaller at $S=32\,768$ than at $S=4096$ for all 32 networks in each task. For XOR, a run succeeds if $y_{\mu,T}t_\mu>0$ for all four inputs. At $S=4096$ and $T=200$, both $R=1$ and $R=8$ gave 497 successful runs out of 512.

% Reuse the BibTeX entries from main.tex in local citation order.
\PrintSupplementReferences

\EndSupplement
\end{document}